\documentclass[aps,physrev,reprint,groupedaddress]{revtex4-2}
\usepackage{graphicx}% Include figure files
\usepackage{dcolumn}% Align table columns on decimal point
\usepackage{bm}% bold math
\newcommand{\mib}[1]{\mbox{\boldmath$#1$}}
\newcommand{\tx}[1]{\textrm{\scriptsize #1}}

\usepackage{color}
\newcommand{\kumiko}[1]{\textcolor{black}{#1}}
\newcommand{\steve}[1]{\textcolor{black}{#1}}

\begin{document}

%\preprint{}

\title{Periodically modulated thermal convection \\ 
associated with Stokes layer instability}


\author{K.~Hori}
\email[]{khori@nifs.ac.jp \\ }
%\thanks{}
\affiliation{National Institute for Fusion Science, Japan}
%\affiliation{%
% Authors' affiliations\\
%  Include all institutions where the work was conducted: department or division, institution, city, state (if relevant), and country, in this order.
%}%


%\date{\today}
\date{September 23, 2026; the Japan Society of Fluid Mechanics Annual Meeting 2026}

\begin{abstract}  %%%%% Ver.2.1 

\kumiko{
  Unsteady boundary shear can fundamentally alter turbulent heat transport \steve{by thermal convection},
  yet the governing mechanisms remain an open question.
  Here we identify the physical mechanisms governing primary transitions in convective heat transport --specifically whether the Nusselt number is suppressed or enhanced relative to the unforced Rayleigh-B\'{e}nard convection case.
  Our analysis combines two data sources of published and new numerical simulations of 
  %Our analysis is based on numerical datasets of 
  two-dimensional thermal convection imposed by a periodically oscillating zonal flow, with the Rayleigh and Prandtl numbers ranging $10^6 \le Ra \le 10^8$ and $0.2 \le Pr \le 7$, respectively. 
  We find that heat transport is suppressed as the forcing frequency decreases, falling below even the steadily sheared convection case. 
  The maximum forcing frequency capable of interacting with convection scales as \steve{the Womersley number} $Wo \sim Ra^{1/3} Pr^{0}$, %in Regime~I$_\infty^{<}$, 
  governed by a balance between the nested Stokes and thermal boundary layers, 
  where $Wo$ represents the domain height relative to the Stokes layer thickness. 
  %; this is consistent with the theory for thermally modulated convection. 
  Furthermore, the \kumiko{sudden} transition from heat-transport suppression to enhancement, as previously observed by Liu {\it et al.}\cite{LIU23}, is shown to occur 
  when the shear Reynolds number based on the forcing amplitude exceeds a threshold, $Re_\tx{S} = Wo\; Re_{\Delta,\tx{C}}$, dictated by the global hydrodynamic instability condition $Re_{\Delta,\tx{C}}$ of the Stokes layer itself (Blennerhassett \& Bassom \cite{BLENNER02}).
  These scaling laws provide a physical foundation for understanding forced convective systems and dynamical shear coupling in \kumiko{geophysical and astrophysical fluids, including} Jupiter's interior. 
  %giant planet interiors.
  %suggesting that torsional oscillations in Jupiter's interior can interact with the overlying molecular-hydrogen convection near the equator via the destablised Stokes layer.}
}

\end{abstract}

%\keywords{}

\maketitle

\section{Introduction  \label{sec:intro}}
%\subsection{}
%\subsubsection{}

The interaction between unsteady shear and 
turbulence represents a fundamental \steve{problem} in non-equilibrium physics \citep[e.g.][]{DAVIS76},
 governing heat, mass, and momentum transport across systems ranging from planetary interiors \citep{HJAFT23} and coastal oceanography \citep{NIELSEN92} to plasma confinement \citep{HALLA01}. 
A canonical manifestation of time-periodic shear is Stokes' second problem \citep[e.g.][]{KUNDU12}, %IMAI79,
in which an oscillating boundary induces horizontal shear \steve{into} the bulk fluid.
Its primary effects are confined to the Stokes boundary layer,
 whose dimensional thickness $\delta_{\tx{S}*}$ is given by $(2\nu/\omega_*)^{1/2}$,
 where $\omega_*$ is the forcing frequency and $\nu$ is the kinematic viscosity \steve{of the fluid}.
Analogous to stationary shear flows, this laminar state can destabilise and transition to turbulence, 
 which could play a role in enhancing the transport \citep{DAVIS76}. 
While early theories 
found conditions for local linear stability \citep[e.g.][]{vonKER74,HALL78}, 
 \citet{BLENNER02} established a global stability theory, over the entire oscillation cycle, that yielded the critical oscillatory Reynolds number $Re_{\Delta,\tx{C}}$,
 later linked to the ratio of the shear/wall Reynolds number $Re_\tx{S}$ to the Womersley number $Wo \sim \delta_{\tx{S}*}^{-1}$.
Subsequently, direct numerical simulations have enabled the characterisation of non-linear dynamics and intermittent bursting phenomena \citep[e.g.][]{HINO76,VITTORI98,OZDEMIR14,SANDOVAL25}, demonstrating the rich physics governing time-dependent boundary layers.

More recently the influence of temporal variability on %thermal
convection has been a subject of active debate. 
For instance, high vibration --modelled via the buoyancy term in the momentum equation--
 was reported to significantly enhances heat transport, compared to standard, unforced Rayleigh-B\'{e}nard convection \citep{WANG20}.
Subsequent studies have expanded this focus to other configurations,
 including boundary-modulated thermal convection \citep{YANG20,URBAN22,LIU23}, 
 cylindrical Taylor-Couette flow \citep{VERSCHOOF18},
 and its mixture with centrifugal convection \citep{ZHONG25}. 
\citet{ZHONG25} pointed out that the enhancement reported in earlier studies \citep[e.g.][]{LIU23} %for high amplitude
 is reminiscent of that observed in strongly (stationarily) sheared convection \citep[e.g.][]{BLASS20,YERRA24},
 \steve{showing that} heat-transport suppression is the characteristic effect of nonzero forcing frequencies in their centrifugal setup.
In this \kumiko{article}, we demonstrate that this suppression mechanism also holds for 2d cartesian, thermal convection.

Within the framework of the Grossmann-Lohse theory,  
\citet{YANG20} considered Rayleigh-B\'{e}nard convection periodically modulated by the bottom-plate temperature
 --referred to here as thermally modulated convection, as distinct from the dynamically modulated convection discussed above. 
For a given fixed modulation magnitude,
 they identified three regimes with respect to the forcing frequency, determined by the competition amongst three boundary layers:
 thermal, momentum, and thermal Stokes boundary layers. 
Here the thermal Stokes layer is a modified boundary layer that develops when temperature, rather than velocity,
 is periodically forced at the boundary.

Note that the physical response differs fundamentally, depending on whether a thermal or dynamical variable modulates the convection. 
Consider, for example, the quasi-static limit of zero forcing frequency ($\omega \rightarrow 0$)\kumiko{, while its amplitide is fixed to be nonzero}. 
Non-oscillatory shear tends to suppress convection \citep[e.g.][]{DEARDORFF65,GOLUSKIN14}[see also later in %Appendix,
 \kumiko{Table~\ref{tab:sheared-RB}] when the shear remains mild and acts weakly; 
 this is analogous to Taylor dispersion.%in laminar flows
} 
% --though this no longer holds
% if the background shear is sufficiently strong to drive a large-scale circulation in the bulk \citep[e.g.][]{BLASS20,YERRA24}.
%
In contrast, thermally modulated convection in the zero-frequency limit \kumiko{for a given forcing magnitude} yields a larger
 effective temperature difference between the boundaries, equivalent to an increased Rayleigh number effectively; this thereby enhances heat transport in the limit\kumiko{, as indicated in  \citet{YANG20}}.
This stark contrast highlights the fundamental distinction between dynamically and thermally modulated convection.

In this \kumiko{article} we elucidate the physical mechanisms governing dynamically modulated convection, 
 based on the framework of \citet{YANG20} and the Grossmann-Lohse theory. 
By analysing datasets from previous studies \citep{LIU23,LIU25} alongside our new numerical simulations \citep{LC}, %(a brief model overview in Appendix~\ref{sec:model}A), 
 we identify what determines first-order transitions in convective heat transport 
 --specifically, whether the Nusselt number $Nu$ becomes suppressed or enhanced relative to the unforced baseline case.

\vspace{-1em}
\kumiko{
\section{Models \label{sec:models} }  %Mathematical and numerical m
}

We consider two-dimensional Rayleigh–B\'{e}nard convection under the Boussinesq approximation
 in a planar Cartesian domain $(x,z)$
 to investigate the convective heat transport. %\steve{as measured by the Nusselt number}.
The $x$- and $z$-axes represent the zonal (horizontal) and radial (vertical) directions, respectively.
Lengths are non-dimensionalised by the layer height $H$, velocity by the free-fall speed $(g \alpha H\Delta T)^{1/2}$, and 
temperature by the boundary temperature difference $\Delta T$, 
where $\alpha$ is thermal expansivity, and $g$ is gravitational acceleration.
The non-dimensional governing equations for velocity $u=(u,w)$, temperature $T$, and pressure $p$ are:
\begin{eqnarray}
 && \nabla\cdot\mib{u} = 0   \;,  \label{eq:continuity} \\
 && \frac{\partial \mib{u}}{\partial t} + \mib{u}\cdot\nabla \mib{u}
 = -\nabla p + \left( \frac{Pr}{Ra} \right)^{1/2} \nabla^2 \mib{u} + T \hat{\mib{z}}  \;, \quad \label{eq:momentum} \\
\textrm{and} \quad &&
 \frac{\partial T}{\partial t} + \mib{u}\cdot\nabla T
 = \frac{1}{(Ra \; Pr)^{1/2}} \nabla^2 T \;,  \label{eq:thermal} 
\end{eqnarray}
where $\hat{\mib{z}}$ is the vertical unit vector.
The system is governed by the Rayleigh and Prandtl numbers:
\begin{equation}
 Ra = \frac{g\alpha \Delta T H^3}{\nu\kappa} 
 \qquad \textrm{and} \qquad Pr = \frac{\nu}{\kappa} \; , 
\end{equation}
where %$\nu$ is the kinematic viscosity and 
$\kappa$ is the thermal diffusivity. 
Note that time $t$ in this system is scaled by the free-fall time scale $(H/(g\alpha\Delta T))^{1/2}$, 
 which can be re-expressed as $(Pr/Ra)^{1/2} \tau_\nu$ with the viscous time $\tau_\nu = H^2/\nu$.

Both top ($z=1$) and bottom ($z=0$) walls are impenetrable and isothermal.
The top boundary is no-slip ($u=0$),
 whereas periodic shear is driven through the lower boundary as
\begin{equation}
 u_\tx{b}(t) = a_\tx{b} \sin{\omega_\tx{b} t}  \; ,
\end{equation}
 where $a_\tx{b}$ and $\omega_\tx{b}$ denote the dimensionless forcing amplitude and angular frequency, respectively.
Horizontal boundary conditions at $x=0$ and $\Gamma$ are periodic,
 where $\Gamma$ denotes the aspect ratio. 
The Couette-type forcing is parameterised by the shear Reynolds number \citep[e.g.][]{YERRA24}: 
 \begin{equation}
   Re_\tx{S} = \frac{a_* H}{\nu}  %=  \frac{a (g\alpha H \Delta T)^{1/2} H}{\nu}
            = a_\tx{b} \left( \frac{Ra}{Pr} \right)^{1/2} 
 \end{equation}
 with $a_*$ being the dimensional velocity amplitude of the bottom forcing.   
The corresponding Richardson number is $Ri = Ra/(Pr\;Re_\tx{S}^2) = 1/a_\tx{b}^2$, measuring the ratio between buoyancy and imposed shear. 
The modulation frequency is quantified by the Womersley number \citep[e.g.][]{ZHONG25},
 defined with the Stokes boundary layer thickness $\delta_{\tx{S}*}$: 
 \begin{equation}
   Wo  = \frac{H}{\delta_{\tx{S}*}}  %= H \left( \frac{\omega_*}{2\nu} \right)^{1/2}
       = \left( \frac{\omega_\tx{b}}{2} \right)^{1/2} \left( \frac{Ra}{Pr} \right)^{1/4}  = \frac{1}{\delta_\tx{S}} 
   \label{eq:Wo_deltaS}
 \end{equation}
 %where $\omega_*$ is the dimensional forcing frequency (see also sec.~\ref{sec:intro})
Note that this is inversely proportional to the dimensionless Stokes layer thickness $\delta_\tx{S}$ in the model. 
Alternatively, time-periodic boundary layer studies often adopt an oscillatory Reynolds number \citep[e.g.][]{OZDEMIR14}: 
\begin{equation}
  Re_\Delta = \frac{a_* \delta_{\tx{S}*}}{\nu} 
   %= a_* \left( \frac{2}{\nu \omega_*} \right)^{1/2}  %\frac{a_*}{(\nu \omega_*)^{1/2}} 
   %= a_* \left( \frac{T_*}{\pi \nu} \right)^{1/2} 
   = a_\tx{b} \left( \frac{2}{\omega_\tx{b}} \right)^{1/2} \left( \frac{Ra}{Pr} \right)^{1/4} 
   = \frac{Re_\tx{S}}{Wo}  \;,
\end{equation} 
 which relates to $R = Re_\Delta/2$ in \citet{BLENNER02} and to $Re = \pi^{1/2} Re_\Delta$ in \citet{SANDOVAL25}. 
Hereafter we adopt $Wo$ to distinguish forcing frequency effects from non-oscillatory shear $Re_\tx{S}$.

%% ---------------
 \begin{table*}%[H] add [H] placement to break table across pages
   \caption{Selected cases of our spectral simulation. 
   For $Ra = 10^8$, $Pr = 7.1$, and $\Gamma = 3$.   
   The baseline case for unforced convection (Fig.~\ref{fig:RB_base}) is indicated in bold.
   The column $t_\tx{int}$ lists integration time; $Nu_\tx{b}$\citep{LIU23} presents values taken from Table~II of \citet{LIU23} for comparison.
     \label{tab:sheared-RB}}
 \begin{ruledtabular}
  %\vspace{3mm}
  %\centering
 \begin{tabular}{rl rlrr ccc ccc cc}
  %\hline
  $a_\tx{b}$ & $\omega_\tx{b}$  & $Re_\tx{S}$ & $Ri$ & $Wo$ & $Re_\Delta$ 
  & $N_x$ & $N_y$ & $t_\tx{int}$ & $Nu$ & $Nu_\tx{b}$ &  $Nu_\tx{b}$\citep{LIU23}  %\tablenotemark{*} 
  & rms $|\mib{u}|$ & $\max{ |w| }$  \\ %&  peak $\omega_\tx{t}$ \\
  \hline
   0 & -- &  0  & $\infty$ &  -- &  0  
   &  ~512 &    128 &  3800  
   & 25.1 &  25.1 %~$\pm$   
   & 23.6~ &  0.153  & 0.41 \\ %(0.45,  % Re = 574,  Nu = 30.3~??   
     &    &     &          &     & 
   &{\bf1024}&{\bf256}&3800 & 28.2~ &{\bf28.1~}&        &  0.174  & 0.46 \\ %(0.38, %&  0.64 \\  % Re = 652 
     &    &     &          &     & 
   &  2048 &   512 &   3127 &  28.1~ & 28.1~   &        &  0.175  & 0.46 \\ %(0.39, % Re = 656 
\quad \\
   1 &  1 &   3753 &  1  &  43~ &  87   
   & 1024 &    256 &  3860 &  17.2~ & 17.6~   &    16.6~   \\
   3 &    &  11259 & 0.1 &      & 260   
   & 1024 &    256 &  4225 &  11.3~ & 11.4~   &    10.8~   \\
   7 &    &  26271 & 0.02  &    & 606
   & 1024 &    256 &  4000 &  ~8.95 & ~8.96   &    ~6.76 \\
  11 &    &  41282 & 0.008 &     & 953   
   & 1024 &    256 &  3760 &  ~8.11 & ~8.11   &    ~6.84   \\
%  15 &  1 & ~512 &    128 &  1482 &  40.5~    \\
  15 &    &  56294 &0.0044&      & 1300    
   & 1024 &    256 &  3980 &  ~7.54 & ~7.64   &    ~8.26   \\
  16 &    &  60047 &0.0039&      & 1386   
   & 1024 &    256 &  3792 &  36.5~ & 36.5~   & --   \\ 
     &    &        &     &       &   
   &      &        &  4545 &  ~8.14 & ~6.97   & --  \\ 
  17 &    &  63800 &0.0035&      & 1473    
   & 1024 &    256 &  4120 &  54.8~ & 54.6~   &    41.03   \\     
%%%  
 \quad \\
%0.01   & 0.1 & 1024 &  256 &  3920 &   ** & 25.0  & -- & -- & -- &  0.42 \\ 
%       & 0.5 &      &      &  4000 &   ** & 22.3  & -- & -- & -- &  0.04 \\ 
 1 & 0.01&   3753 &  1  &  4.3 &  866~   
 & 1024 &  256 &   6300 &  15.8~ & 15.3~  & -- \\ %& -- & -- & -- & {\bf0.02} \\ 
   & 0.1 &        &     & 13.7 &  274~ 
 & 1024 &  256 &   7660 &  12.9~ & 12.8~  & -- \\
%%
%   & 1  &        &     &  43.3 &  86.6 
% & 1024 &  256 &   3860 &   17.2~ & 17.6~  & 16.6~ \\ %& -- & -- &  0.04 \\ 
%
   & 10 &        &     &  137~ &  27~   
 & 1024 &  256 &  4980 &   23.2~ & 22.8~  & -- \\ %& -- & -- & -- &  0.21 \\ 
   & 100&        &     &  433~ &  8.7 %8.66  
 & 1024 &  256 &  4070 &   28.0~ & 28.2~  & -- \\
   &    &        &     &      &      
 & 1024 &  512 &  4020 &   26.6~ & 27.4~  & -- \\    
\quad \\
 1 &  0 &  3753 &  1  &  0 &  $\infty$ 
 & 1024 &  512 &  4271 &   22.5~ & 22.6~  & -- \\ %& -- & -- & -- &  0.07 \\
%%%
%  \hline
 \end{tabular}
 \end{ruledtabular}
%  \quad \\
\end{table*}
% ---------------

%\quad 

%
Our analysis combines two data sources:
(i) published datasets focused on amplitude dependence $a_\tx{b}$ (corresponding to $375 \le Re_\tx{S} \le 63800$;
 Table~II in \citet{LIU23} and Table~1 in \citet{LIU25}), 
 and (ii) an extended suite of new simulations systematically investigating frequency dependence $\omega_\tx{b}$
 ($1 < Wo \le 433$; Table~\ref{tab:sheared-RB}; see also \citet{LC} for the full dataset).
Control parameters span $10^6 \le Ra \le 10^8$ and $0.5 \le Pr \le 7.1$, 
 while $2\le \Gamma \le 3$ is assumed.
Whereas the previous studies adopted lattice Boltzmann methods (LBM), 
 our simulations were executed using the pseudo-spectral solver Dedalus2 \citep{BURNS16,BURNS20}
 employing Fourier series in $x$ (the number of gridpoints $N_x =$ 512-2048) and Chebyshev polynomials in $z$ ($N_z =$ 128-512).  
A baseline resolution of $(N_x, N_z) = (1024,256)$ was adopted for most runs,
 ensuring that the thin Stokes layer at high frequencies was resolved by multiple grid points
 (see also the following subsection).
Time integration is performed using a semi-implicit second-order Runge-Kutta scheme, 
 treating linear and nonlinear terms implicitly and explicitly, respectively.
All runs were integrated for durations no shorter than the viscous time, $t \sim (Ra/Pr)^{1/2}$,
 to ensure statistical stationarity and eliminate initial transient growth; 
 this is essential in 2d convection, where Nusselt numbers can exhibit prolonged transient growth 
 compared to 3d systems \citep[e.g.][]{LINDBORG23}.
By comparison, spectral methods avoid the inherent numerical dissipation present in LBM approaches \citep[e.g.][]{LBM}.
We also note that the previously published LBM datasets \citep{LIU23,LIU25} were computed with some runs integrated for durations significantly shorter than a viscous time.
In our spectral simulations we carefully evaluate these accuracy considerations.

\begin{figure}%[h]
%\begin{center}
 \hspace{-6mm}
 \includegraphics[bb= 0mm 2mm 142mm 134.5mm, clip, width=0.85\linewidth]{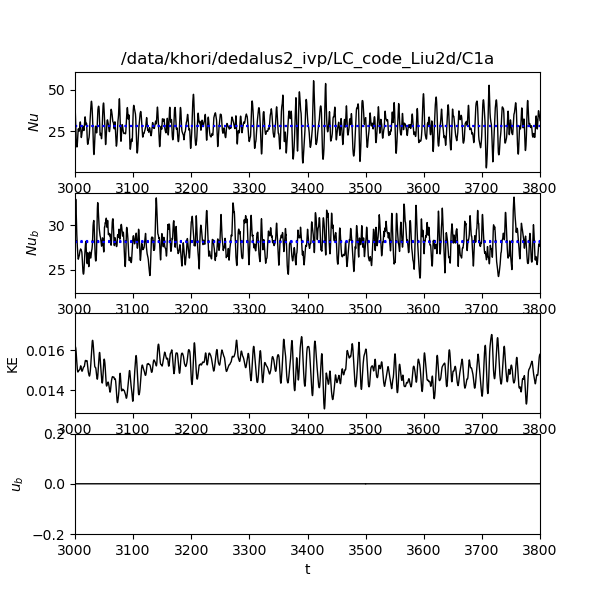} \\
 \includegraphics[bb= 0mm 9mm 145mm 62mm, clip, width=0.85\linewidth]{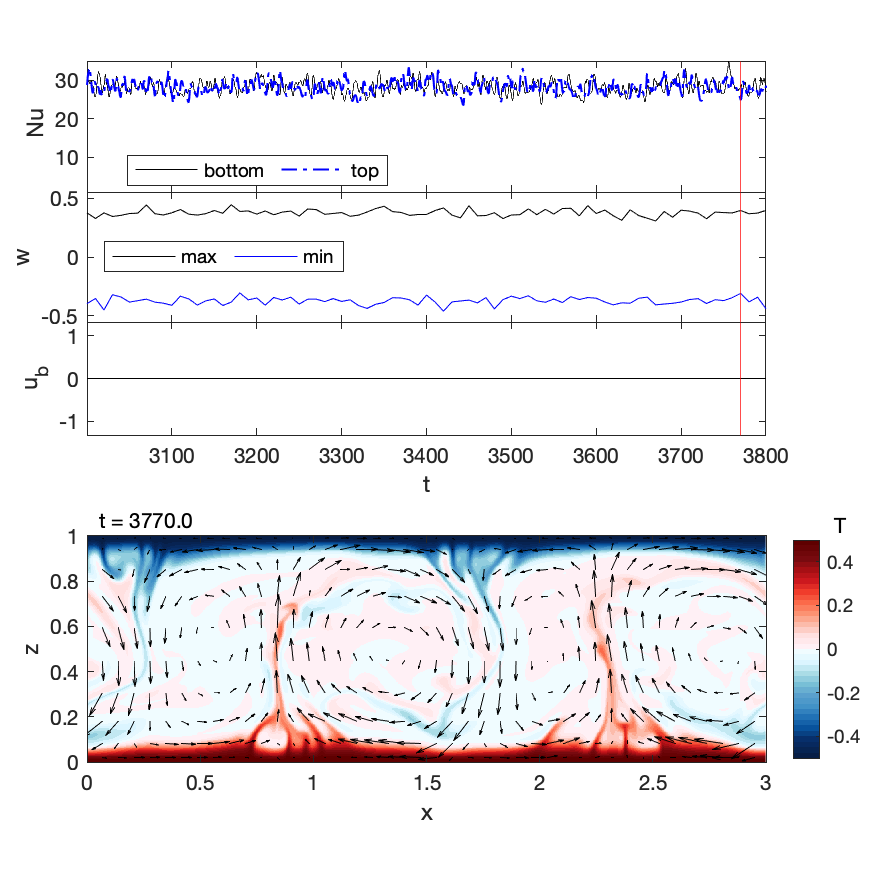} 
%\end{center}
   \caption{Baseline thermal convection 
   for $Ra = 10^8, Pr = 7.1$, $\Gamma = 3$, and $a_\tx{b} = 0$. %Re_\tx{S}/Wo = 
  From top to bottom, time-evolution of the global Nusselt number $Nu$, bottom Nusselt number ${Nu}_\tx{b}$, kinetic energy, velocity $u_\tx{b}$ imposed at the bottom plate, 
  and a spatial pattern of velocity (arrows) and temperature (colours) fields in a snapshot. 
  In the two top panels temporally mean values are indicated by the horizontal dashed lines. 
   \label{fig:RB_base} }
\end{figure}

Overall heat transport is evaluated via the volume-averaged Nusselt number: 
 $Nu = (Ra\;Pr)^{1/2} \langle wT\rangle - \langle {\partial T/\partial z} \rangle$ 
 where $\langle \cdot \rangle$ denotes a full-domain spatial average.
The wall-heat flux at the lower boundary, $Nu_\tx{b} = - \overline{ {\partial T/\partial z} }$, 
 is monitored specifically to isolate boundary layer dynamics,
 where an overbar %\overline{\cdot}$ 
 denotes an average over $x$ at a given~$z$\kumiko{; likewise $Nu_\tx{t}$ denotes the heat flux at the top boundary}. 
Unforced base runs when $a_\tx{b} = 0$ establish reference values
 for a given set of parameters and the boundary conditions.
Benchmark runs at $Ra=10^8$ and $Pr=7.1$ (i.e. infinite $Ri$) are demonstrated in Figure~\ref{fig:RB_base},  %confirm spatial convergence,
 yielding a baseline heat transport of $Nu \sim 28.2$,
 consistent with the top boundary value, $Nu_\tx{b} \sim 28.1 \equiv Nu_0$. 
Also the rms velocity $|\mib{u}| = \sqrt{u^2 + w^2}$ is approximately 0.15,
 while the peak horizontal and vertical velocities reach $\max{|u|} \sim 0.38$ and $\max{|w|} \sim 0.46$, respectively. 
We adopt these values as the baseline %scales %($Nu_0$ and $u_0$),
 to quantify the influence of lower-boundary forcing (where $a_\tx{b} > \textrm{rms }|\mib{u}|$, $\max{|u|}$, and $\max{|w|}$)
 on the heat transport, particularly the normalised Nusselt number $Nu_\tx{b}/Nu_0$.

\begin{figure}%[h]
%\begin{center}
 \hspace{-5mm}
 \includegraphics[bb= 0mm 2mm 142mm 134.5mm, clip, width=0.85\linewidth]{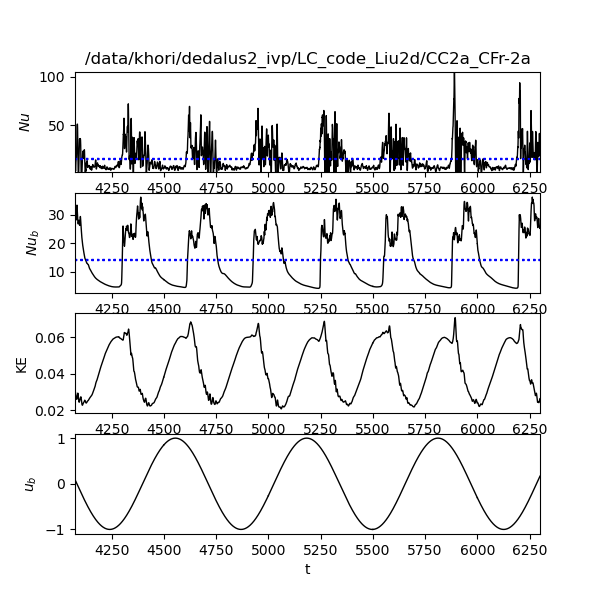} \\
 \includegraphics[bb= 0mm 9mm 145mm 62mm, clip, width=0.85\linewidth]{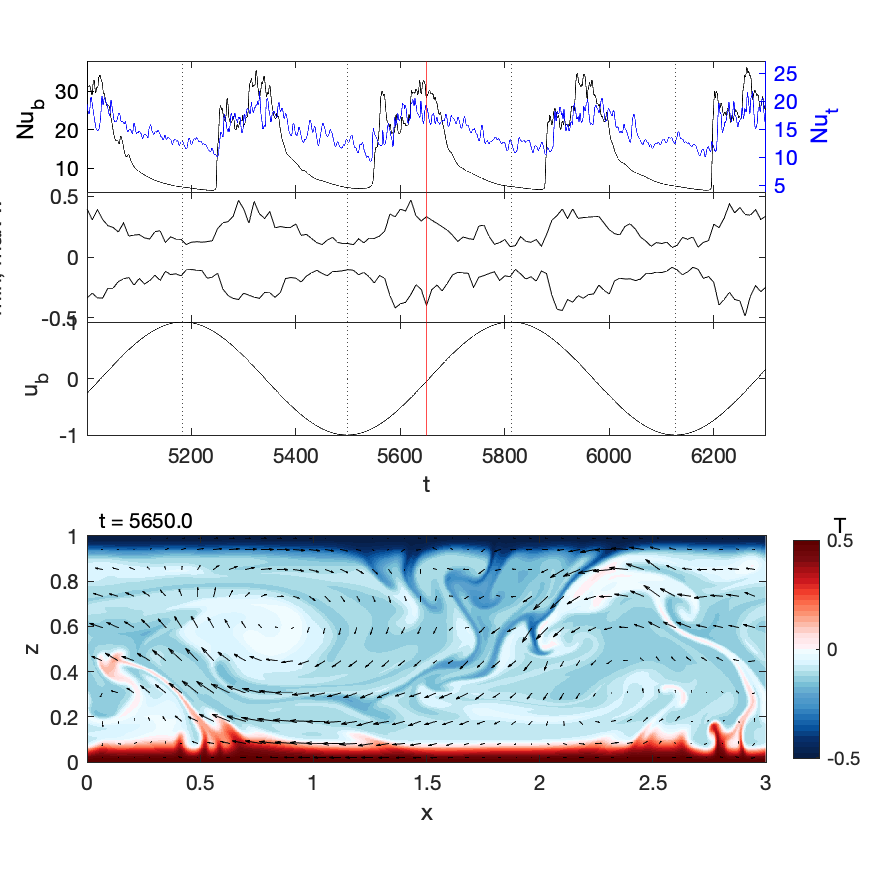}
%\end{center}
  \caption{Similarly to Fig.~\ref{fig:RB_base} but for periodically modulated convection for $a_\tx{b}= 1$ and $\omega_\tx{b}=10^{-2}$, i.e. $Re_\tx{S}/Wo = 866$. %(adopted from \citet{KH}); 
   \label{fig:evolution_freq1e-2_amp1} } 
\end{figure}

Figure~\ref{fig:evolution_freq1e-2_amp1} illustrates an example of modulated convection, 
 where the bottom plate oscillates with frequency $\omega_\tx{b} = 10^{-2}$ and amplitude $a_\tx{b}=1$
 superimposed on the baseline convective flow described above. 
This case implies $Ri = 1$ while $Re_\tx{S} = 3753$ and $Wo = 4.3$. 
As the bottom boundary velocity $u_\tx{b}$ oscillates between the positive and negative phases (the fourth panel), 
 the domain-integrated kinetic energy displays periodic cycles with half the period of the bottom forcing (third panel). 
Similar oscillations are evident in the time evolution of the Nusselt numbers (first and second panels).
Notably the kinetic energy timeseries exhibits a characteristic kink in each cycle, e.g. at $t\sim 5250$,
 triggering a primary burst that precedes a peak in the $Nu_\tx{b}$ timeseries. 
These bursts occur as the forcing velocity decelerates towards zero,  $|u_\tx{b}| \rightarrow 0$. 
This behaviour is reminiscent of phase-dependent bursting phenomena observed in purely hydrodynamic Stokes layers 
 during intermittent turbulence at \kumiko{$Re_\Delta \gtrsim 500$-$600$} \citep[e.g.][]{HINO76,VITTORI98,OZDEMIR14}. 
Remarkably the case presented here corresponds to $Re_\tx{S}/Wo = Re_\Delta = 866.4$, which indeed falls within the intermittently turbulent regime; we address this below in Section~\ref{sec:results_amp}.

% 
%The transport suppression and recovery behaviour (as detailed in the main text) is robust across all diagnostic definitions of the Nusselt number. 
\kumiko{Table~\ref{tab:sheared-RB} shows that there is negligible difference between the diagnostic definitions of the Nusselt number, $Nu$ and $Nu_{\tx{b}}$, on time averages. 
Figure~\ref{fig:BLs}a} plots the normalised Nusselt numbers as a function of frequency $\omega_\tx{b}$ for $Ra = 10^8$ and $Pr=7.1$. 
\kumiko{Resolutions of $(N_x, N_z) = (1024, 256)$ were employed for all cases with $\omega_\tx{b} \le 10$; for the high-frequency case of $\omega_\tx{b} = 100$ we adopted a finer vertical resolution ($N_z = 512$) 
to properly resolve the Stokes layer and ensure numerical precision (Table~\ref{tab:sheared-RB}; also see the Appendix and Figs.~\ref{fig:profiles}e-h).}
The bottom Nusselt number $Nu_\tx{b}$, as mostly used above, is represented by blue asterisks,
 while black crosses and dots denote the top boundary value $Nu_\tx{t}$ and the full-domain spatial average $Nu$, respectively. 
All three measures collapse onto a single curve within 3\%,
 demonstrating that the frequency-dependent modulation of heat transport is independent of the choice of Nusselt number definition
 across the regime investigated here. 
 %across the parameter regime investigated here. %at least. 
\\

%**** figure S1 ***********************

%**** figure S2 ***********************
%\vspace{1em}

%***********************

\quad

\section{Results  \label{sec:results}}

We first illustrate the role of forcing frequency $\omega_\tx{b}$ in relative heat transport
 at fixed amplitude, $a_\tx{b} = 1$, %(sec.~\ref{sec:results_freq}).
 using our new pseudo-spectral dataset \citep{LC}. 
Here the magnitude slightly exceeds the unforced convective speed (when $a_\tx{b}=0$; \kumiko{Fig.~\ref{fig:RB_base}}) %in Appendix)
 --characterised above by rms~$|\mib{u}|$ and $\max{|w|}$-- by several factors, 
 maintaining a background flow and its shear while remaining in the weak-shear regime. 
We then extend our analysis to strong-shear regimes by varying amplitude $a_\tx{b}$ and holding frequency, $\omega_\tx{b} = 1$.  
Reanalysing published datasets across varying $a_\tx{b}$ \citep{LIU23,LIU25} allow us to link heat-transport transitions directly to the hydrodynamic stability of oscillatory sheared flows, or the Stokes boundary layer. 

%\quad 

%\vspace{-1em}
\subsection{\kumiko{Low frequency to suppress transport} \label{sec:results_freq}}

\begin{figure}%[h]
%\begin{center}
\hspace{-5mm}
 \includegraphics[width=1.05\linewidth]{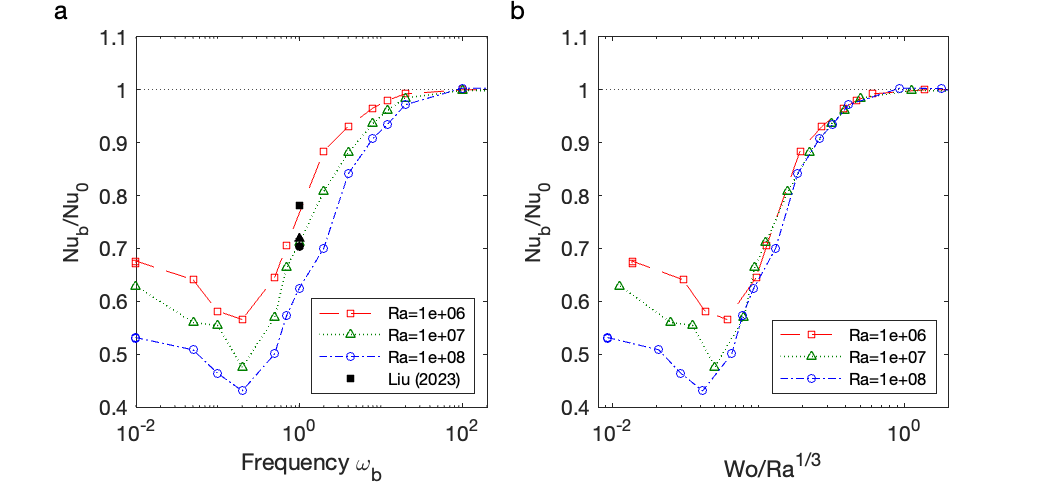} 
%\end{center}
%\vspace{-2em}
  \caption{Normalised Nusselt number ${Nu}_\tx{b}/{Nu}_0$ for $a_\tx{b} = 1$. 
  As a function of (a) forcing frequency $\omega_\tx{b}$ and 
  (b) $Wo/Ra^{1/3}$,  %$\omega_\tx{b} Ra^{-1/6}$. 
  for $Pr = 7.1$ and varying $Ra$. 
  Different symbols, curves, and colours represent cases for different $Ra$ values.
  %of $10^6$ (cyan), $10^7$ (orange), and $10^8$ (yellow).
  Black filled symbols in panel~a indicate \citet{LIU23}'s LBM data for comparison.
  \label{fig:vs_freq_amp1} }
\end{figure}

Figure~\ref{fig:vs_freq_amp1}a displays the Nusselt number $Nu_\tx{b}$ measured at the bottom boundary,
 normalised by its unforced baseline value $Nu_0$, as a function of $\omega_\tx{b}$.
Here we vary the Rayleigh numbers $Ra$ from $10^6$ to $10^8$ at fixed Prandtl number $Pr = 7.1$ and aspect ratio $\Gamma = 3$.
Different symbols, line styles, and colours denote distinct $Ra$ values; see the legend of the panel. 
For comparison, previous numerical data from \citep{LIU23}, based on lattice Boltzmann methods (LBM), are plotted as filled black circles. 
Overall, relative heat transport decreases with increasing $Ra$. 
We note that our pseudo-spectral dataset yields systematically lower $Nu/Nu_0$ values than the LBM data, 
 reflecting the lower numerical dissipation of our spectral scheme (\kumiko{Sec.~\ref{sec:models}}). %(see Appendix). 

At low frequencies $\omega_\tx{b}$, the normalised Nusselt number $Nu_\tx{b}/Nu_0$ is reduced below unity\kumiko{, falling down to 43\% below even the steadily sheared convection (80\% for $\omega_\tx{b} = 0$; see the bottom row of Table~\ref{tab:sheared-RB}).
I}t monotonically recovers towards the unforced baseline, ${Nu}_\tx{b}/{Nu}_0 \rightarrow 1$, as $\omega_\tx{b}$ increases.  
This recovery shifts to higher frequencies at larger $Ra$. 
These observations demonstrate that periodic boundary modulations act primarily to suppress, rather than enhance, 
 convective heat transport. 
This suppression aligns with (non-oscillatory) weakly sheared convection --corresponding to the low-$\omega_\tx{b}$ limit of the present model %(sec.~\ref{sec:intro})
 (see discussion in Introduction)-- 
 and supports the findings of \citet{ZHONG25} for centrifugal convection. 
Conversely, the negligible impact of forcing at high $\omega_\tx{b}$ reflects classical Stokes layer physics, 
 where high-frequency oscillations remain confined within an increasingly thin viscous sublayer. 
These results highlight the central role of the nested oscillatory boundary layer \steve{structure} at the lower wall.

We thereby consider how the Stokes layer determines the cutoff frequency beyond which forcing no longer alters convective heat transport.
%%As evident from the figure, this occures in smooth transition, rather than a sudden change. 
\steve{In thermally modulated convection \citet{YANG20} termed such a cutoff} the \lq onset' frequency, $\omega_\tx{onset}$, 
 and showed that it arose from an interplay between the thermal boundary layer and a thermally modified Stokes layer. 
Here we adopt their framework to predict the scaling for $\omega_\tx{onset}$ under mechanical boundary driving of the current model.

In developed convection for $Pr > 1$, the thermal boundary layer of thickness $\delta_\theta$ is nested within the viscous/momentum layer of $\delta_u$ in the unforced state, i.e. $\delta_\theta < \delta_u$.
Meanwhile, the laminar Stokes boundary layer forms where temporal acceleration balances viscous diffusion, yielding a dimensionless thickness {$\delta_\tx{S} \sim  \omega_\tx{b}^{-1/2}$} \kumiko{(eq.~\ref{eq:Wo_deltaS})}. %in Appendix). % or sec.~\ref{sec:intro}).  
As the forcing frequency increases and $\delta_\tx{S}$ shrinks,
 the primary interaction governing heat transport occurs when the Stokes layer thickness becomes comparable \steve{with} the thermal layer thickness, 
 that is, $\delta_\tx{S} \sim \delta_\theta$. 
Taking $\delta_\theta \sim {Nu}^{-1}$ within the Grossmann-Lohse \kumiko{regime I$_\infty^{<}$ or III$_\infty$ ($Nu \sim Pr^0 Ra^{1/3}$) \citep{GL01,SHISHKINA17,LS24}}, %and $Re \sim Pr^{-1} Ra^{2/3}$)
 this boundary-layer balance yields 
\begin{equation}
 \omega_\tx{onset} \sim Pr^{1/2} Ra^{1/6}  \quad 
     \textrm{or} \quad 
  {Wo}_\tx{onset} \sim Ra^{1/3} Pr^{0}  \;.  \label{eq:omega_onset}
\end{equation}
In contrast to thermally modulated convection \cite{YANG20}, 
 where thermal modulation yields $\omega_\tx{onset} \sim Pr^{-1/2} Ra^{1/6}$, 
 mechanical boundary forcing exhibits a distinct Prandtl-number dependence due to direct momentum coupling.

Our prediction is tested in Figure~\ref{fig:vs_freq_amp1}b, 
 where the horizontal axis is rescaled as $Wo/Ra^{1/3}$ as derived above.  
This rescaling collapses the $Nu_\tx{b}$ data at higher frequencies ($\omega_\tx{b} \lesssim 1$) across different $Ra$, 
 confirming that the heat transport recovery frequency scales as $\omega_\tx{b} \sim Ra^{1/6}$ 
 and verifying that the dynamics are governed by competing boundary layers. 
The dependence on $Pr$ at fixed $Ra$ is similarly validated (see \citet{LC} for details).

%**** figure 3 ***********************
%\vspace{1em}
\begin{figure}%[h]
%\begin{center}
 \includegraphics[bb= 0mm 6mm 90mm 165mm, clip, width=0.6\linewidth]{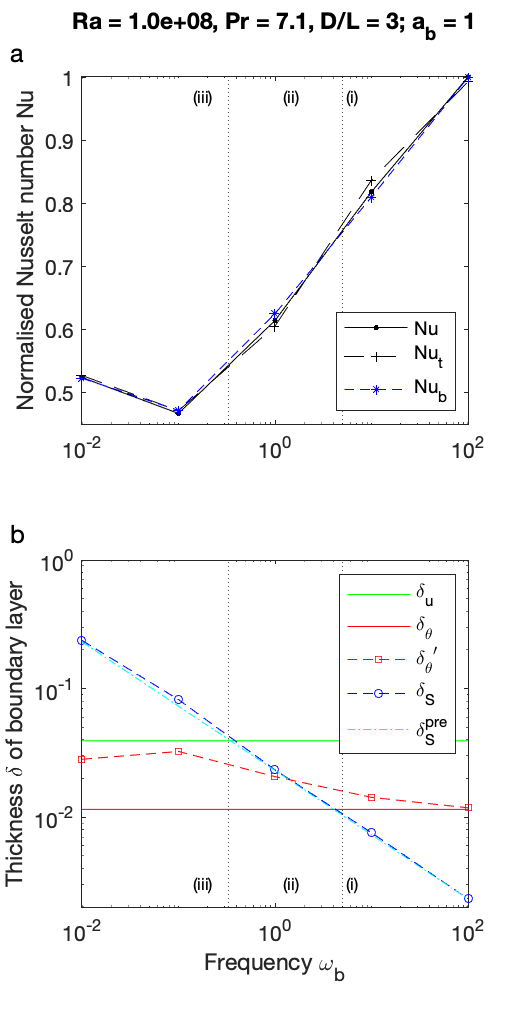}
%\end{center}
 %\vspace{-2mm}
 \caption{\kumiko{Forcing angular frequency $\omega_\tx{b}$ versus (a) three diagnostic definitions of Nusselt numbers and  
 (b) boundary layer thicknesses.} For $a_\tx{b} = 1$, $Ra = 10^8$, and $Pr = 7.1$, i.e. $Re_\tx{S} = 3753$. 
 %[cf.~\citet{KING09}]. 
   \label{fig:BLs} }
\end{figure}

%**** figure 4 ***********************
%\vspace{1em}

%***************************

%
To test this boundary-layer interplay,
 Figure~\ref{fig:BLs}\kumiko{b} compares the individual thicknesses of all three layers across forcing frequencies,
 adopting the boundary-layer analysis of \citet{KING09}; see Appendix~\ref{sec:thicknesses}
 for diagnostic details and Figure~\ref{fig:profiles} for exact vertical profiles. 
The solid red and green horizontal lines mark the measured thicknesses of the thermal ($\delta_\theta$) and momentum ($\delta_u$)
 boundary layers, respectively, in the unforced baseline when $a_\tx{b} = 0$.  
Since $Pr > 1$, the thermal sublayer is indeed nested within the viscous layer, i.e. $\delta_\theta < \delta_u$. 
The blue circles and dashed lines show the computed Stokes layer thickness ($\delta_\tx{S}$) as functions of $\omega_\tx{b}$, 
while theoretical values ($\delta_\tx{S}^\tx{pre}$; eq.~\ref{eq:Wo_deltaS}) are indicated by the cyan curve.
Their close agreement confirms that the oscillatory sublayer is fully resolved across all frequencies explored here (Fig.~\ref{fig:profiles}). 
As expected, $\delta_\tx{S}$ decreases monotonically with increasing $\omega_\tx{b}$, intersecting the baseline viscous layer
 ($\delta_\tx{S} \sim \delta_u$) at $\omega_\tx{b} \sim 0.35$
 and the baseline thermal layer ($\delta_\tx{S} \sim \delta_\theta$) at $\omega_\tx{b} \sim 5$. 
These intersection points, indicated by vertical dotted lines,
 partition the frequency domain into three distinct dynamical regimes: Regions (i), (ii), and (iii), ordered from high to low $\omega_\tx{b}$.

Notably, near the transition between Regions (i) and (ii),
 the Nusselt numbers recover to approximately 75\% of the unforced baseline value $Nu_0$ \kumiko{(Fig.~\ref{fig:BLs}a)}. %(Fig.~\ref{fig:BLs_top} in Appendix). %{fig:BLs_top}
This supports our theoretical prediction (eq.~\ref{eq:omega_onset}),
 which posits that heat transport recovery initiates when the Stokes layer thickness $\delta_\tx{S}$ becomes comparable
 to the unforced thermal boundary layer thickness $\delta_\theta$. 
Note that this leading-order balance neglects modifications to the thermal boundary layer
 induced by the forcing oscillation. 
To examine this effect, we explicitly measure the thermal boundary layer thickness in forced ($\omega_\tx{b}\ne 0$) simulations too;  
 the results (labelled as ${\delta_\theta}^\prime$) are shown by red circles and dashed lines in Fig.~\ref{fig:BLs}\kumiko{b}. 
Although periodic forcing modestly thickens the thermal sublayer beyond the baseline value $\delta_\theta$,
 this modification remains within a factor of a few, and the thermal layer remains strictly nested within the momentum layer $\delta_u$.
We thus conclude that our leading-order boundary-layer balance provides a robust description of the transport recovery dynamics.

In thermally modulated convection 
 \citet{YANG20} also identified an optimal state that maximised transport enhancement, producing a peak in $Nu$, 
 which was accounted for by an interplay with the momentum boundary layer of thickness $\delta_u$; 
 this marks the transition between Regions (ii) and (iii) therein. 
In our mechanically modulated system,  
 an optimal forcing effect corresponds to maximum transport suppression (recall discussion in Introduction), %(sec.~\ref{sec:intro}),
 yielding a trough in $Nu$ rather than a peak (Fig.~\ref{fig:vs_freq_amp1}a-b).  
%
%Despite this inversion, their framework remains applicable: 
% the Region (ii)-(iii) transition similarly occurs when the Stokes layer thickness matches the baseline viscous layer thickness,
% i.e. $\delta_\tx{S} \sim \delta_u$. 
%We note, however, that 
The detailed dynamics in Region (iii) likely depend on \kumiko{the momentum layer dynamics;  
%the underlying baseline convection scaling, such as $Re$-scaling across the parameter space;  
 this will be reported in detail %in a forthcoming paper 
 \citep{LC}.
}

 %\quad

%**** figure 5 ***********************
%\vspace{1em}
\begin{figure}%[h]
\begin{flushleft}
 \includegraphics[bb= 8mm 0mm 85mm 76mm, clip, width=0.6\linewidth]{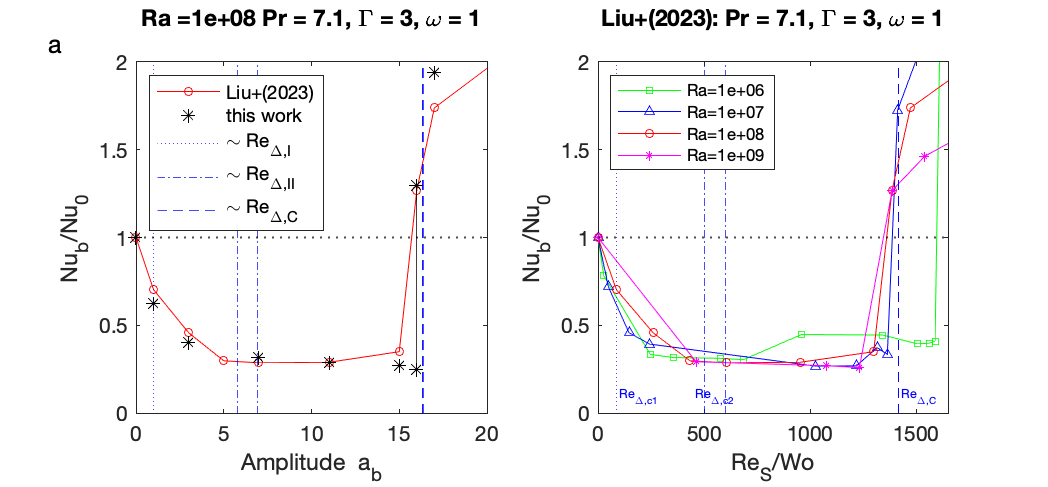} \hspace{0.4\linewidth} \\
 %\vspace{-5mm}
 \includegraphics[bb= 84mm 0mm 216mm 84mm, clip, width=1.0\linewidth]{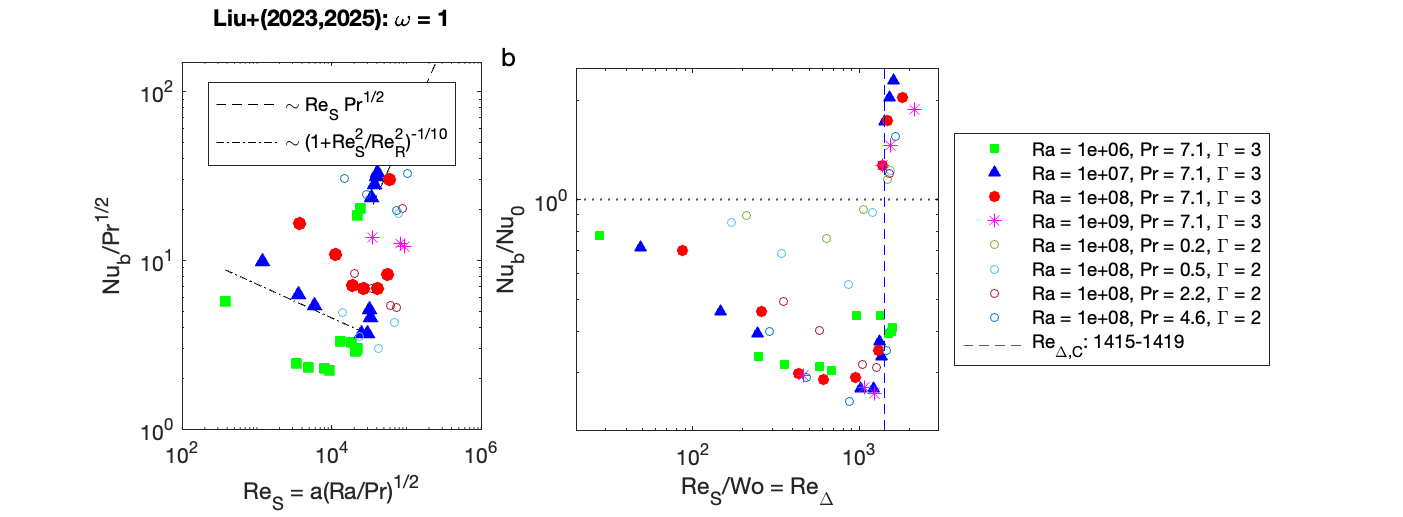} 
\end{flushleft}
\vspace{-2em}
  \caption{Normalised Nusselt number ${Nu}_\tx{b}/{Nu}_0$ for $\omega_\tx{b} =1$. 
  (a) As a function of forcing amplitude $a_\tx{b}$
  for $Ra = 10^8$, $Pr =7.1$, i.e. $Wo = 43$, and $\Gamma = 3$ (table~II of \citet{LIU23}). 
  Black asterisks represent our spectral simulation data. 
  Vertical blue lines indicate values $Re_{\Delta} (\omega_\tx{b}/2)^{1/2} (Pr/Ra)^{1/4}$ for Stoke layer transitions: see the legend for the meanings. 
  (b) As a function of $Re_\tx{S}/Wo$ in logarithmic scales, where all available data for varying $Ra$, $Pr$, and $\Gamma$ (including table~1 of \citet{LIU25}) are plotted: see the legend for the meaning of the symbols.
  The blue vertical dashed lines indicated the threshold $Re_{\Delta,\tx{C}}$ for the purely hydrodynamic instability of the Stoke layer \citep{BLENNER02,BLENNER06}.
   \label{fig:vs_amp_freq1} } 
\end{figure}
%***************************

%\vspace{-1em}
\subsection{\kumiko{High amplitude to enhance transport} \label{sec:results_amp} }

The preceding findings exemplify the central role of the Stokes boundary layer in modulated thermal convection 
 when forcing \steve{magnitudes remain} mild and shear acts weakly. 
We now investigate strong-shear regimes by increasing $a_\tx{b}$, while holding $\omega_\tx{b} = 1$. 
\citet{LIU23,LIU25} provided these datasets spanning various $Ra$, $Pr$ and $\Gamma$,
 based on LBM simulations. 
Figure~\ref{fig:vs_amp_freq1}a displays these LBM data (red circles and solid lines) for $Ra = 10^8$, $Pr=7.1$, and $\Gamma =3$,
 alongside our spectral simulation results (black asterisks). 
Despite quantitative discrepancies attributable to numerical dissipation in the LBM approach,
 both methods exhibit consistent overall trends. 
Specifically, heat transport $Nu_\tx{b}$ initially decreases as $a_\tx{b}$ increases from zero,
 before recovering toward the baseline value $Nu_0$ and eventually enhancing transport, i.e. $Nu_\tx{b}/Nu_0 > 1$,  
 once $a_\tx{b}$ exceeds a critical threshold $a_\tx{c}$.
The primary question is what physical mechanism governs this transition. 
\citet{LIU23} attributed the transport enhancement to the destabilisation of the thermal boundary layer
 in fully developed convection, proposing an empirical scaling $a_\tx{c} \sim Ra^{-0.2}$
 while leaving its $Pr$-dependence unknown.

\begin{figure}%[h]
%\begin{center}
 \includegraphics[bb= 0mm 0mm 90mm 76mm, clip, width=0.49\linewidth]{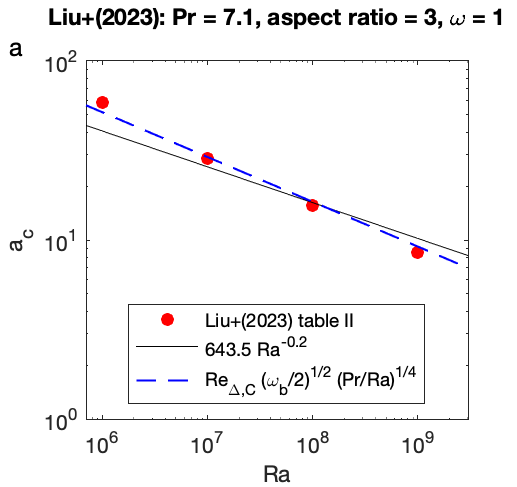}
 \includegraphics[bb= 0mm 0mm 90mm 76mm, clip, width=0.49\linewidth]{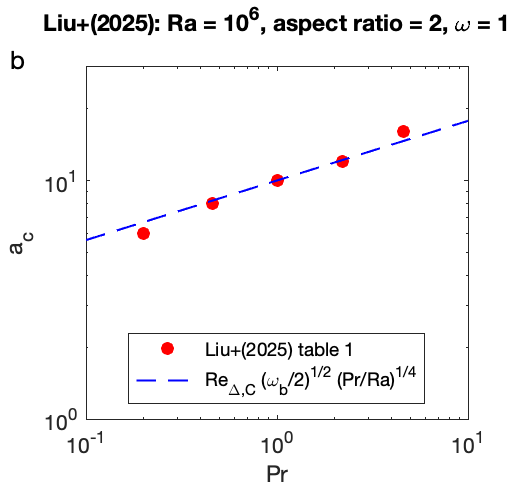}
%\end{center}
%\vspace{-2em}
  \caption{Dimensionless critical amplitude $a_\tx{c}$ for $\omega_\tx{b} =1$. As a function of (a) $Ra$, for $Pr = 7.1$ and $\Gamma =3$ [cf. Figure~8b in \citet{LIU23}], and (b) $Pr$ for $Ra = 10^8$ and $\Gamma =2$ \citep{LIU25}. 
    %Red dots represent previous numerical data \citep{LIU23,LIU25}, while black asterisks show our spectral simulation data. %%($V_\tx{c}$ or $V_\tx{osc}$ in their Table~II).
    Blue dashed lines in both panels shows the prediction (eq.~\ref{eq:crit_SBL}) by the Stokes layer instability criterion. 
    For comparison, the black solid line in panel~a indicates a scaling law proposed by the previous study,
    where the prefactor is tentatively set to 433.5 here for visualisation without physical justification.
    \label{fig:crit_vel_new} }
\end{figure}

However, we point out two limitations of their interpretation:
(i) the empirical scaling did not fit their numerical data well,
 yielding a smaller exponent and leaving the prefactor arbitrary \kumiko{(see later in Figure~\ref{fig:crit_vel_new}),} %in Appendix), 
and (ii) their theoretical framework did not explicitly consider the dynamics of the oscillating boundary.
Indeed, the temporal evolution and spatial flow patterns in representative cases 
 %(e.g. fig.~\ref{fig:evolution_freq1e-2_amp1} in Appendix) 
 are reminiscent of pure Stokes layer instability 
 wherein thermal driving plays no active role. %(see Introduction). %(sec.~\ref{sec:intro}),
For instance, some timeseries (e.g. Fig.~\ref{fig:evolution_freq1e-2_amp1}) exhibit high-frequency fluctuations, like \lq zig-zag' behavours. 
Although they might superficially resemble 
 numerical resolution artifacts, 
 both experimental and numerical studies (albeit distinct geometries) have reported that intermittently turbulent Stokes layers naturally undergo phase-dependent bursting phenomena
 during the decelerating phase of the oscillation cycle \citep[e.g.][]{HINO76,VITTORI98}.

We therefore suspect that the transition in convective heat transport arises from, or is triggered by,
 the purely hydrodynamic stability of the oscillatory boundary layer.
In Figure~\ref{fig:vs_amp_freq1}a we overlay key hydrodynamic regime transitions using vertical blue lines,
 following the classification of \citet{OZDEMIR14}: 
 (I) the transition from laminar to disturbed flow ($Re_{\Delta ,\tx{I}} \sim 86$, dotted lines), % for crit.wavenum. of ~0.5, 
 corresponding to a phase-dependent local instability for finite/bounded layers \citep{vonKER74}; 
 (II) the transition to intermittently turbulent flow ($500 \lesssim Re_{\Delta , \tx{II}}\lesssim 600$, dashed-dotted), characterised by phase-dependent bursting phenomena; 
 and (III) the transition to flow destabilised across the entire oscillation cycle 
  ($1415 \lesssim Re_{\Delta , \tx{C}} \lesssim 1419$, dashed),
  representing a global (Floquet) instability \citep{BLENNER02,BLENNER06}. 
Interestingly, these thresholds appear to correlate with the ${Nu}_\tx{b}/{Nu}_0$ curve, %: 
% heat transport begins to undergo suppression near transition (I),  
% reaches its minimum near or beyond threshold (II),
% and turns toward enhancement past the transition (III). 
 particularly the turning point toward enhancement past the transition (III).
We here note that at $a_\tx{b} = 16$ our spectral simulations exhibit highly unsteady behaviour,
 transitioning from enhancement (${Nu}_\tx{b}/{Nu}_0 > 1$) to suppression (${Nu}_\tx{b}/{Nu}_0 < 1$) over the time evolution (black asterisks connected by a black solid line).

This global instability criterion defines a critical forcing velocity amplitude $a_\tx{crit}$: 
\begin{eqnarray}
 a_\tx{crit} &= & 
 Re_{\Delta,\tx{C}} \left( \frac{\omega_\tx{b}}{2} \right)^{1/2} \left( \frac{Ra}{Pr} \right)^{-1/4}  \; \nonumber \\ 
  \quad \textrm{or} & \quad 
  Re_\tx{S,crit} & =  \quad Re_{\Delta,\tx{C}} \; Wo  \; .
 \label{eq:crit_SBL}
\end{eqnarray}
Figure~\ref{fig:vs_amp_freq1}b tests this hypothesis against all available data,
 spanning various $Ra$, $Pr$, and aspect ratio $\Gamma$.
Here the horizontal axis represents the normalised Reynolds number $Re_\tx{S}/Wo = Re_\Delta$, i.e. oscillatory Reynolds number,   
 with distinct symbols presenting the dataset for each parameter set; see the legend for the meanings.  
The collapse, anchored by the instability condition (vertical dashed line), 
 holds robustly across varied $Ra$, $Pr$, and $\Gamma$.
An exception occurs at $Ra = 10^6$ (green squares), where the criterion underpredicts the transition point, 
 likely because these lower-$Ra$ cases do not reach a fully \steve{turbulent} convective state \citep{LC}. %(sec.~\ref{sec:results_freq}).
Nonetheless, the pure Stokes layer instability criterion remarkably predicts the onset of heat-transport recovery.

\kumiko{Figure~\ref{fig:crit_vel_new}a %in Appendix
  depicts} the critical amplitudes $a_\tx{crit}$ only
 as a function of $Ra$, while the $Pr$-dependence is shown in figure~b. 
The blue dashed line in each panel represents the theoretical Stokes layer condition (eq.~\ref{eq:crit_SBL}),
 revealling remarkable agreement with the numerical data --including the exact prefactor. 
For comparison, panel~a also displays the scaling proposed originally \citep{LIU23}, %$\sim Ra^{-0.2}$, 
 which fails to capture the slope of the numerical data and leaves the prefactor arbitrary.
% (tentatively set to 433.5 here for visualisation without physical justification). 
%
%All these results demonstrate that the heat-transport enhancement regime where $Nu_\tx{b}/Nu_0 > 1$ is governed by
% the hydrodynamic instability of the Stokes boundary layer itself, rather than the thermal convective boundary layer. 

%**** figure 6 ***********************
%\vspace{1em}
%***************************
 
\begin{figure}%[b]
%\begin{center}
 \includegraphics[bb= 0mm 4mm 133mm 120mm, clip, width=0.95\linewidth]{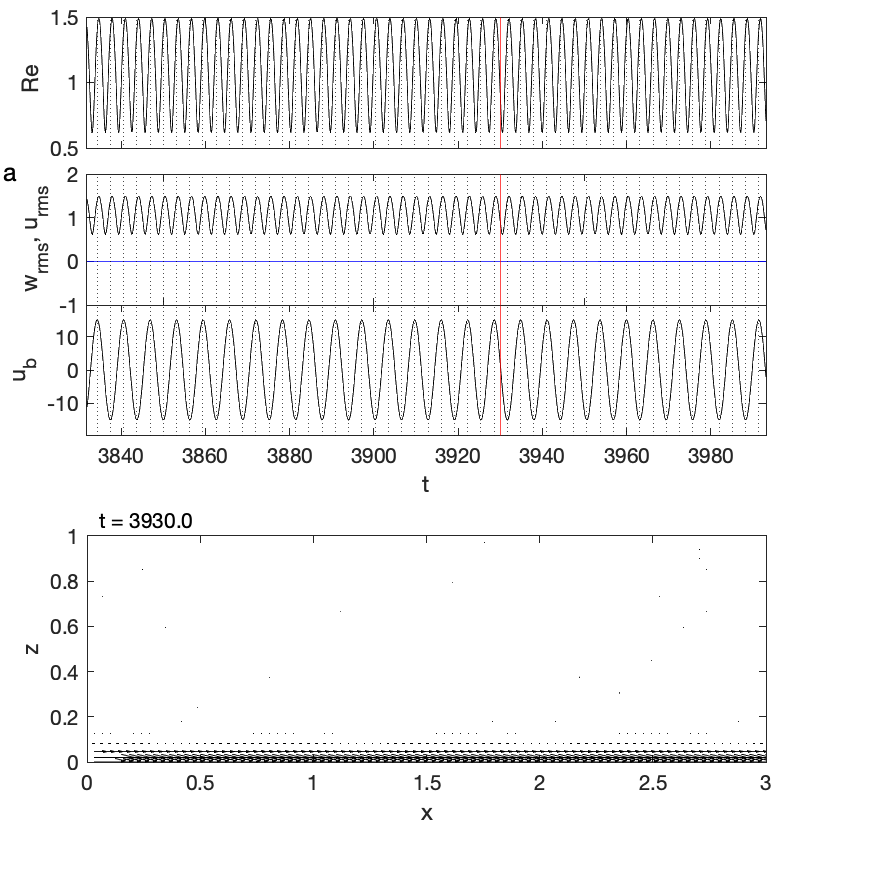} \\ 
 \includegraphics[bb= 0mm 8mm 133mm 120mm, clip, width=0.95\linewidth]{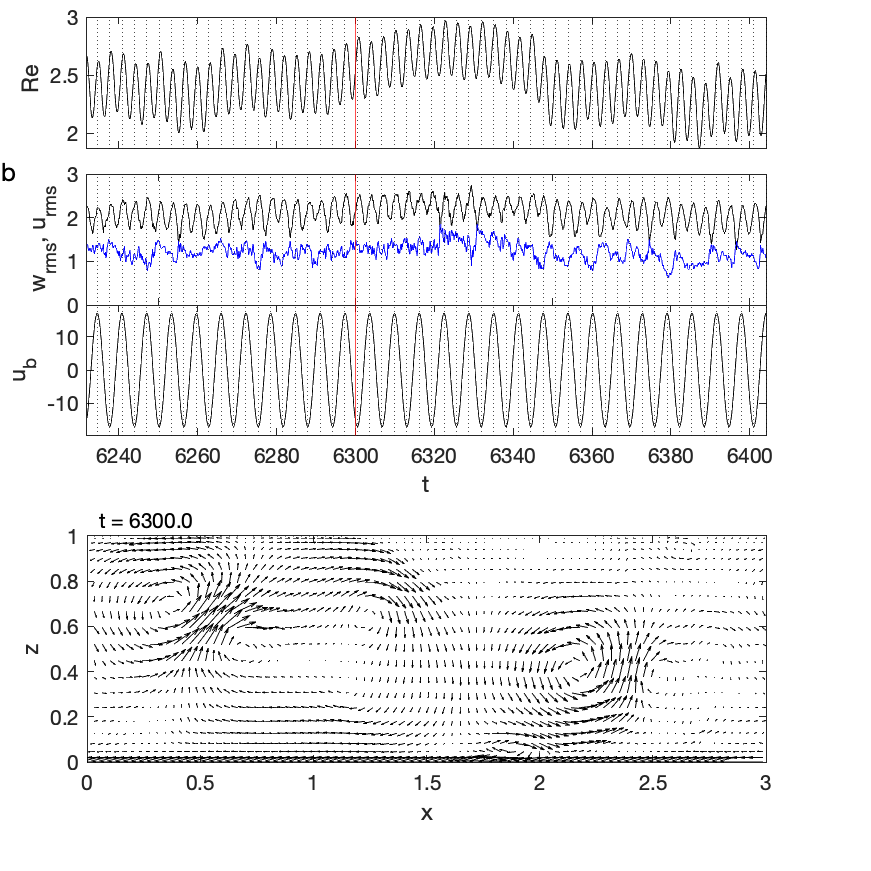} 
%\end{center}
%\vspace{-2em}
  \caption{Purely hydrodynamic simulations where the buoyancy term is omitted, decoupling the temperature equation. For (a) $a_\tx{b} = 15$ and (b) $17$, i.e. \kumiko{$Re_\tx{S}/Wo = Re_\Delta = 1300$} and $1473$.
  In each figure black and blue curves in the top panel represent time evolution of $u_\tx{rms}$ and $w_\tx{rms}$, respectively; the middle panel displays the velocity $u_\tx{bot}$ imposed at the bottom plate for guidance. Vectors in the bottom panel illustrate velocity field $(u,w)$ at a chosen time: see the panel for the exact time.
  Note that time is presented in the free-fall time unit (provided $Ra = 10^8$ and $Pr = 7.1$) for comparison with the corresponding convective cases
  (e.g. Fig.~\ref{fig:evolution_freq1e-2_amp1}). %\ref{fig:RB_base}-
   \label{fig:evolution_no_Buoyancy} }
\end{figure}

%
To demonstrate the purely hydrodynamic origin of these dynamics,
 we perform non-thermal simulations in which the buoyancy term in momentum equation (\ref{eq:momentum}) is omitted,
 fully decoupling the flow from temperature equation (\ref{eq:thermal}). 
Figure~\ref{fig:evolution_no_Buoyancy}a and b display results for $a_\tx{b} = 15$ and $17$, 
 respectively, at $Ra=10^8, Pr=7.1,$ and $\Gamma =3$. 
Note that in the corresponding convective system, the critical threshold $a_\tx{crit}$ falls between these two amplitudes, 
 marking the transition from heat-transport suppression to enhancement. %$Nu_\tx{b}/Nu_0 > 1$.  
Each panel displays, from top to bottom,
 the time evolution of the rms horizontal ($u_\tx{rms}$, black) and vertical ($w_\tx{rms}$, blue) velocities, 
 the imposed lower-boundary velocity ($u_\tx{b}$),
 and an instantaneous velocity field ($\mib{u}$) snapshot. 
Here, although buoyancy is omitted,
 we retain the free-fall time scale for direct comparison with Fig.~\ref{fig:evolution_freq1e-2_amp1}. 
For $a_\tx{b} = 15$ (Fig.~\ref{fig:evolution_no_Buoyancy}a),
 $u_\tx{rms}$ oscillates with constant amplitude while $w_\tx{rms} \sim 0$ (top panel), 
 indicating a stable, laminar solution characteristic of Stokes's second problem. 
This is confirmed by the snapshot (bottom), which reveals motion localised strictly near the bottom plate
 and virtually quiescent fluid in the bulk.

In contrast, Fig.~\ref{fig:evolution_no_Buoyancy}b displays the corresponding timeseries and snapshot for $a_\tx{b} = 17$, above the critical threshold.
Now both $u_\tx{rms}$ and $w_\tx{rms}$ amplify and undergo pronounced temporal modulation (top panel),
 demonstrating that the laminar parallel shear flow is no longer stable. 
This instability is evident in the spatial velocity field (bottom panel), which exhibits vigorous fluid motion throughout the domain, 
 with disturbances originating in the Stokes layer driving large-scale circulations in the bulk. 
These purely hydrodynamic tests confirm that
 the oscillatory shear flow destabilises above $a_\tx{crit}$, or $Re_{\Delta, \tx{C}}$, %to transit to its turbulent state,
 independently of thermal driving. 
When buoyancy is reinstated in full convective simulations,
 this hydrodynamically generated bulk mixing efficiently drives heat-transport enhancement.

We note that observing this hydrodynamic instability is likely facilitated by the domain aspect ratios, $\Gamma = 3$ and $2$, 
 employed in the present models. 
According to \cite{BLENNER02}, %Fig.~2 of 
 the marginal stability curve achieves its minimum critical Reynolds number, $R_\tx{c} = Re_{\Delta ,\tx{C}}/2 \sim 708$, 
 at a streamwise wavenumber $\sim 0.38$, which closely matches the spatial wavenumber of a $\Gamma = 3$ domain. 
The critical Reynolds number increases modestly to $R_\tx{c} \sim 850$ at a wavenumber $0.5$ (corresponding to $\Gamma = 2$), 
 and rises far more steeply at higher wavenumbers. 
This implies that the Stokes layer in narrower domains ($\Gamma \le 1$) or very wide domains ($\Gamma \lesssim 5$)
 would remain substantially more stable, potentially shifting the onset of heat-transport recovery
 to significantly higher forcing amplitudes. %\\

%**** figure 7 ***********************
%\vspace{1em}
%***************************

%\quad 

\section{Summary and discussion  \label{sec:summary}}

We have revisited 2d Rayleigh–B\'{e}nard convection periodically modulated by an oscillating bottom boundary, 
 shedding light on the critical role played by the nested Stokes boundary layer and its instability. 
Our main findings are summarised as follows:
\begin{enumerate}%[label=\roman*)]  %[label=\alph*)]
 \item New numerical data detailing forcing-frequency dependence %\citep{LC} 
 \kumiko{demonstrates that its primary effect is the suppression of heat transport,  
 confirming that
   the maximum frequency capable of interacting with thermal convection scales as \kumiko{$Wo_\tx{onset} \sim  Ra^{1/3} Pr^0$}. 
   This scaling is predicted from a balance between the Stokes and thermal boundary layers (Fig.~\ref{fig:vs_freq_amp1}) within Regimes I$_\infty^{<}$ or III$_\infty$ of the Grossmann-Lohse framework, 
   and is further} validated by direct measurements of the individual boundary layer thicknesses (Fig.~\ref{fig:BLs});
   
 \item Re-analysis of available datasets regarding magnitude dependence \citep{LIU23,LIU25} demonstrates that  
   the \kumiko{drastic} transition from heat-transport suppression to enhancement occurs 
   when the Stokes layer itself becomes unstable globally, as predicted as  \kumiko{$Re_{\Delta,\tx{C}} = Re_\tx{S}/Wo$ (Figs.~\ref{fig:vs_amp_freq1}-\ref{fig:crit_vel_new})}. 
   This purely hydrodynamic origin is exemplified by corresponding non-thermal simulations (Fig.~\ref{fig:evolution_no_Buoyancy}).  %-\ref{fig:crit_vel_new}). 
\end{enumerate}
These results are consistent with the framework of thermally-modulated Rayleigh–B\'{e}nard convection \citep{YANG20} and mechanically-modulated centrifugal convection in cylinders \citep{ZHONG25}. %for moderate Rossby number of 0.05

\kumiko{
Steadily sheared %Rayleigh-B\'{e}nard 
convection also exhibits a transition from heat-transport suppression to enhancement \citep[e.g.][]{BLASS20,SCAG14} 
 as the background shear strengthens to drive a large-scale circulation (LSC) in the bulk.  
\citet{BLASS20} highlighted the roles of the Monin-Obukhov length and Richardson number $Ri$ in the regime classification,  
while observing similarities to pure (non-thermal) plane-Couette flows. 
Because both the Monin-Obukohov length and $Ri$ characterise the relative importance of buoyancy versus shear,
this contrasts with our present finding that buoyancy plays no explicit role in defining the transition criterion for the unsteadily sheared convection (eq.~\ref{eq:crit_SBL}). 
This discrepancy may stem from limitations in current numerical datasets. %, which rely exclusively on 2d simulations, for example. 
It remains an open question what brings these distinct mechanisms of heat transport enhancement between steadily- or oscillatory- sheared convection.
}

\kumiko{
We note, however, the limitation of the present two-dimensional study,
 which cannot fully capture the inherently three-dimensional dynamics of the Stokes layer instability and its transition to turbulence \citep[e.g.][]{OZDEMIR14,SANDOVAL25} such as inflectional instability. 
Extending this framework to fully three-dimensional systems represents a crucial next step to clarify how these boundary layer instabilities modulate turbulent convection. 
}

Despite these limitations, the findings from the current 2d models have important implications for %a range of 
geophysical and astrophysical systems. %(sec.~\ref{sec:intro}). 
In particular, %the onset frequency (eq.~\ref{eq:omega_onset}) implies 
the two criteria obtained here imply that
 zonal modulations in a planetary equatorial region --such as varying differential rotation of Earth's inner core \citep{Wang2024} and torsional oscillations in Jupiter's interior \citep{HJAFT23}-- may well lie within the regime where outer-envelope convection interacts %directly
 with these oscillations. % \citep{KH}.
For instance, adopting representative Jupiter parameters \citep{FRENCH12} at %$0.97 R_\tx{jup}$ 
 97\% of the planet's radius --thermal conductivity $k = 1.7$ W\;$^\circ$K$^{-1}$\;m$^{-1}$, 
$\kappa = 9.4\times 10^{-7}$\;m$^2$\;s$^{-1}$, 
$\nu = 3.5 \times 10^{-7}$\;m$^2$\;s$^{-1}$, 
$\alpha = 1.7 \times 10^{-4}$\;$^\circ$K$^{-1}$, 
$g = 24$\;m\;s$^{-2}$, and pressure scale height $H = 8.1 \times 10^5$\;m--  
together with an interior heat flux $F = 5.4$\;W\;m$^{-2}$ (or $7.5$\;W\;m$^{-2}$ \cite{LI18}) yields $Ra = \alpha g F H^4/(\kappa \nu k) \sim 1.6\times 10^{34}$ ($2.2\times 10^{34}$) and $Pr = \nu/\kappa \sim 0.4$ there.
These values give an critical number from (\ref{eq:omega_onset}) of $Wo_\tx{onset} \sim 3 \times 10^{11}$, %($2.5 (2.8) \times 10^{11}$)
which is several orders of magnitude higher than that of torsional oscillations with periods of 7.6-12 years, namely $Wo = H/\delta_{\tx{S}*} \sim (1.2$-$1.6) \times 10^5$,
where the Stokes layer thickness $\delta_{\tx{S}*}$ in the equatorial region is estimated to be 5.2-6.5\;m. 
Also, the same parameter set yields an oscillatory Reynolds number of $Re_\Delta = a_{*} \delta_{\tx{S}*}/\nu \sim 3\times 10^4$ for a torsional oscillation amplitude of $a_{*} = 2 \times 10^{-3}$\;m\;s$^{-1}$ \citep{BLOXHAM24}.
This exceeds the instability threshold (eq.~\ref{eq:crit_SBL}), i.e. $Re_{\Delta,\tx{C}} \sim 1.4 \times 10^3$, required to destabilise the Stokes layer and enhance convective heat transport. 
Together, these estimates suggest that zonal oscillations originating in Jupiter's metallic region can indeed interact with convection in the overlying molecular hydrogen envelope near the equator, governed by the nonlinear Stokes layer dynamics at their interface.

\appendix*
\setcounter{figure}{0}
\renewcommand{\thefigure}{A\arabic{figure}}
%\setcounter{table}{0}
%\renewcommand{\thetable}{A\arabic{table}}

%\section*{Appendix}

%\quad

\kumiko{
\section{Calculation of boundary layer thicknesses  \label{sec:thicknesses}}
}

\begin{figure}[b]
  %\centering
   \begin{tabular}{lll}
    \hspace{-3mm}
     \includegraphics[bb= 0mm 1mm 110mm 106mm, clip, width=0.5\linewidth]{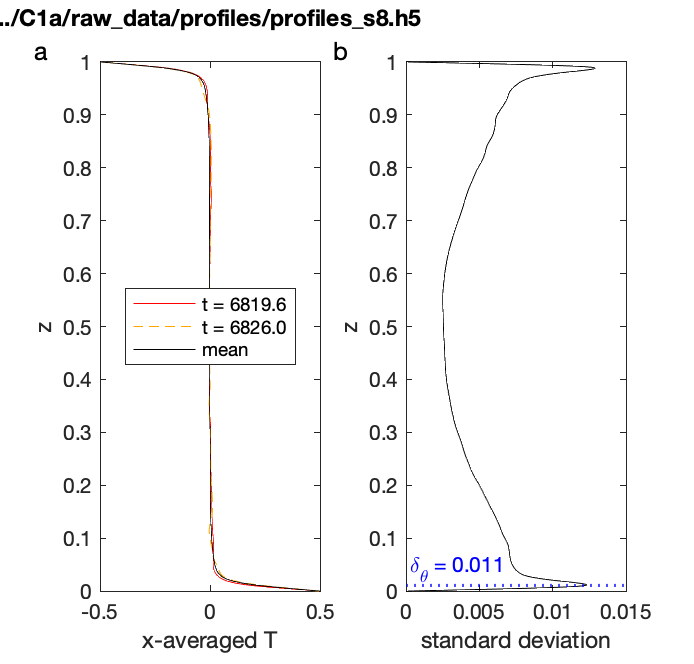} &
     \includegraphics[bb= 0mm 1mm 110mm 106mm, clip, width=0.5\linewidth]{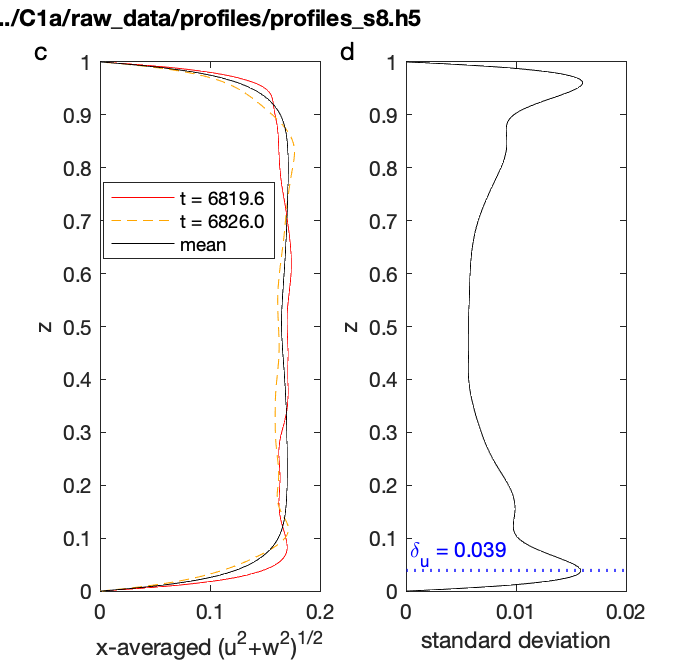} \\
    \quad \\
    \hspace{-3mm}
     \includegraphics[bb= 0mm 1mm 110mm 106mm, clip, width=0.5\linewidth]{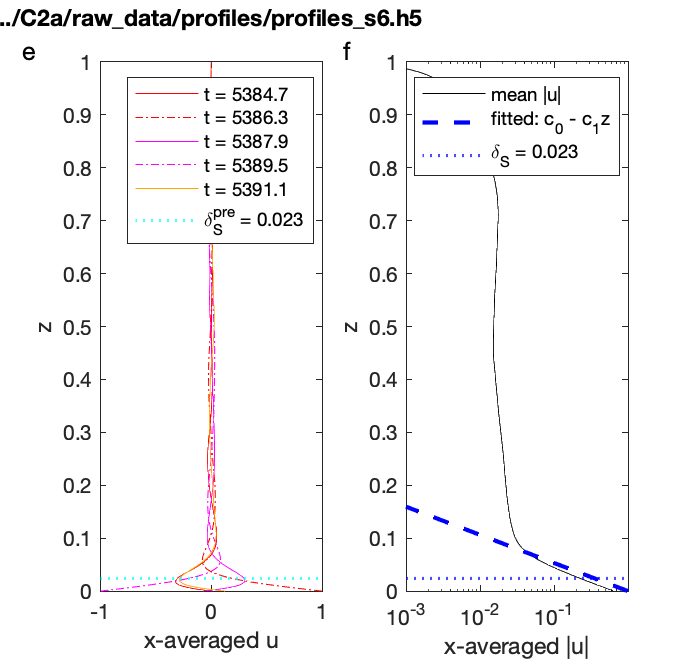}  & 
     \includegraphics[bb= 0mm 1mm 110mm 106mm, clip, width=0.5\linewidth]{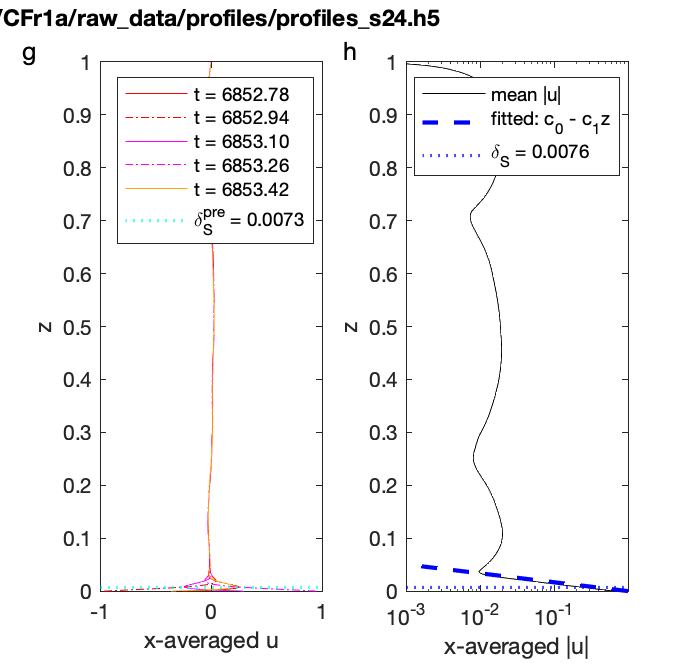} 
   \end{tabular}
   \caption{(a-d) Vertical profiles for unforced convection, $a_\tx{b} = 0$. For $Ra= 10^8$, $Pr=7.1$, and $\Gamma =3$.
    From left to right, (a) mean temperature $\overline{T}$, (b) temperature standard deviation, (c) rms velocity $\overline{|\mib{u}|}$, and (d) rms velocity standard deviation.
    The bottom boundary layer thicknesses are determined by the height of the peaks of the respective standard deviation profiles. 
   (e-h) Profiles of horizontal velocity for modulated convection when $a_\tx{b} = 1$.
   Panels e and f present $\overline{ u }$ in the linear scale and envelope $| \overline{ u }|$ in the logarithmic scale, respectively, for $\omega_\tx{b} = 1$; 
   likewise panels g and h for $\omega_\tx{b} = 10$. 
   Stokes layer thicknesses are determined by the slopes of the linear functions fitted to the logarithmic envelop profiles.
    \label{fig:profiles} }
\end{figure}

We evaluate the thicknesses of the three boundary layers individually,
 following the approach of \citet{KING09}. 
For the thermal and viscous/momentum boundary layers,
 we first construct vertical ($z$) profiles of temperature $T$ and rms velocity $|\mib{u}| = \sqrt{u^2 + w^2}$, respectively, 
 by averaging over $x$ in snapshots
 and subsequently computing their temporal means and standard deviations.
An example is shown in \kumiko{top panels} of Fig.~\ref{fig:profiles} for unforced convection ($a_\tx{b} = 0$)
 at $Ra = 10^8, Pr = 7.1,$ and $\Gamma =3$. 
Panels a and b present 
 the mean temperature $\overline{ T }$ and the standard deviation, respectively.
 %where the overbar denotes a $x$-average. 
The mean temperature gradient is confined primarily to the vicinity of the bottom and top boundaries
 and is negligible in the bulk (panel~a).
This confirms that thermal dissipation, $(\nabla T)^2$, is concentrated within the boundary layers,
 i.e. $\varepsilon_{T,\tx{BL}} \gg \varepsilon_{T,\tx{bulk}}$.
To determine the thickness, we locate prominent peaks in the standard deviation profile (panel~b) \kumiko{using the MATLAB function findpeaks}. 
This enable us to identify a thermal boundary layer thickness of $\delta_\theta \sim 0.011$ in this case,
 as marked by the horizontal dotted blue line. 
\kumiko{This is broadly consistent with the prediction $\delta_\theta^\tx{pre} = {(2Nu)^{-1}} \sim 0.018$, differing by an order-unity factor. 
This supports the assumption used to derive the $\omega_\tx{onset}$ scaling (eq.~\ref{eq:omega_onset}).}

The same procedure is applied to evaluate the viscous/momentum boundary layer $\delta_u$ (panels~c-d). 
Profiles of the mean rms velocity $\overline{|\mib{u}|}$ indicate that 
 viscous boundary layers similarly form near the top and bottom walls (panel~c), where viscous dissipation,
 $(\nabla \mib{u})^2$, is concentrated such that $\varepsilon_{u,\tx{BL}} > \varepsilon_{u,\tx{bulk}}$. 
%Here we note that the relevance of the viscous layer is less clear, compared to the thermal layer above. 
As with the thermal layer, we identify the peak in the standard deviation profile (panel~d)
 to determine the viscous layer thickness, yielding $\delta_u$ of 0.039 in this unforced case. 
\kumiko{This agrees closely with the prediction $\delta_{u}^\tx{pre} = {Re^{-1/2}} = { [\text{rms}\;|\mib{u}|\;(Ra/Pr)^{1/2} ]^{-1/2} }  \sim 0.039$.}
\kumiko{We note, however, that the vertical velocity profiles (panel~c) exhibit noticeable variability in the bulk or near the boundaries, compared to those for the temperature field (panel~a). 
This indicates non-negligible contributions of bulk kinetic energy dissipation, $\varepsilon_{u,\tx{bulk}}$, which may play a role in the dynamics across Regions (ii)-(iii) of Figure~\ref{fig:BLs} and contribute to the optimal suppression of heat transport.}

%\quad 

%**** figure S1 ***********************
%***************************

%
To determine the Stoke layer thickness, we focus specifically on the zonal velocity component $u$.
Because $u$ varies periodically in time, %as induced by the bottom condition,  
 we compile the $x$-averaged profiles, $\overline{ u }$,
 at different phase points throughout the oscillation cycle 
 to construct the time-average of the spatial envelope $|\overline{ u }|$. 
This envelope is then evaluated assuming an exponential decay in $z$,
 obtained by fitting its logarithmic form, $\ln |\overline{ u }|$, to a linear function, $c_0 - c_1 z$. 
Recall that the laminar solution to Stokes' \kumiko{second} problem decays as $\sim \exp{(-\delta_\tx{S}^\tx{pre} z)}$. 
The fitted decay rate $c_1$ thus yields the empirical thickness of the Stokes layer in these numerical experiments.

The bottom panels of Fig.~\ref{fig:profiles} demonstrate this procedure for periodically modulated convection
 at $a_\tx{b} = 1$ and $\omega_\tx{b} = 1$ (panels~e-f) or $10$ (g-h), 
 corresponding to the unforced case as shown in the top panels. 
For $\omega_\tx{b} = 1$, profiles of $\overline{ u }$ on a linear scale (panel~e) show that
 the horizontal velocity oscillates in response to the bottom boundary forcing
 while retaining a well-defined laminar structure. 
For guidance, the height predicted for the Stokes layer ($\delta_\tx{S}^\tx{pre} = 0.023$)
 is indicated by the horizontal dotted cyan line. %, with an arbitrary intercept at $z=0$. 
In panel~f, the logarithmic envelope profile $\ln{ |\overline{ u }| }$ is shown by the solid black curve,
 alongside the fitted linear function $c_0 - c_1 z$ (dashed blue line).
The fitted line aligns closely with the theoretical slope (not shown), yielding an empirical thickness $\delta_\tx{S} =0.023$
 that matches the theoretical prediction $\delta_\tx{S}^\tx{pre}$.
This agreement confirms that
 our diagnostic methodology accurately captures the oscillatory boundary layer thickness.

Applying this approach to the higher frequency case $\omega_\tx{b} = 10$ (panels~g-h), 
 the layer thickness is expectedly thinner, yet reliably identified as $\delta_\tx{S} \sim 0.0076$.
This diagnostic provides a robust check on resolution,
 particularly the required number of vertical gridpoints $N_z$. 
At a fixed resolution of $N_z = 256$, the computed thickness $\delta_\tx{S}$ deviates from $\delta_\tx{S}^\tx{pre}$ for $\omega_\tx{b} > 20$,
 and falls to $\delta_\tx{S} \sim 0.0071$ for $\omega_\tx{b} = 100$ while the prediction  $\delta_\tx{S}^\tx{pre} \sim 0.0023$.
Consequently we employ a finer vertical resolution of $N_z = 512$ for $20\le \omega_\tx{b} \le 100$
 (Fig.~\ref{fig:BLs}) to ensure that true heat-transport recovery is distinguished
 from numerical resolution artifacts. \\

%\quad 

\begin{acknowledgments}

\vspace{-1em}
We acknowledge support from the Japan Society for the Promotion of Science under Grant-in-Aid for Scientific Research (B) No. 24K00694. 
%\kumiko{This work was partly supported
% by the Leeds Institute for Fluid Dynamics at University of Leeds.}
% by the NINS program of Promoting Research by Networking among Institutions (Grant Number 01422301). 
%%and by the Research Institute for Mathematical Sciences, an International Joint Usage/Research Center located in Kyoto University.
The presented numerical simulations were performed in the Plasma Simulator under the NIFS Collaboration Research Program 24KISC010. 
We wish to thank J.~Aurnou and S.~Tobias for helpful discussions and L.~Currie for supporting numerical simulation. 
\kumiko{
The pseudo-spectral framework Dedalus2 \citep{BURNS16,BURNS20} was used to produce the presented new dataset and figures. AI tools such as licensed Gemini were used for editing the language only.}

\end{acknowledgments}

%\bibliography{apssamp_HT}
%\bibliography{apssamp_KH_arXiv}
\providecommand{\noopsort}[1]{}\providecommand{\singleletter}[1]{#1}%

\end{document}